\documentclass[pra, 10pt, twocolumn, tightenlines, longbibliography, aps,superscriptaddress,nofootinbib]{revtex4-2}

\usepackage{amsmath}
\usepackage{graphicx}
\usepackage{color}
\usepackage{amssymb}
\usepackage{mathtools}
\usepackage{braket}
\usepackage{amsmath}
\newcommand{\abs}[1]{\left| #1 \right|}
\usepackage[utf8]{inputenc}
\usepackage[T1]{fontenc}

\usepackage{comment}
\usepackage[normalem]{ulem}
\usepackage{hyperref}
\usepackage{url}
\usepackage{cleveref} 
\hypersetup{colorlinks,
 linkcolor=blue,%
 citecolor=blue,%
 urlcolor=blue
}

\usepackage{hhline}
\usepackage[normalem]{ulem} 

\definecolor{teal}{rgb}{0,0.5,0.5}

\definecolor{capri}{rgb}{0,0.75,1}

\usepackage{float}
\crefname{figure}{Fig.}{Figs.}
\begin{document}

\title{Secondary parametric instabilities in driven Bose-Einstein condensates
}

\author{Premabrata Manna}
\affiliation{Department of Physics, Indian Institute of Technology Guwahati, Guwahati 781039, Assam, India}

\author{S. I. Mistakidis}
\affiliation{Department of Physics and LAMOR, Missouri University of Science and Technology, Rolla, MO 65409, USA}

\author{P. G. Kevrekidis}
\affiliation{Department of Mathematics and Statistics, University of Massachusetts Amherst, Amherst, Massachusetts 01003-4515, USA}

\affiliation{Department of Physics, University of Massachusetts Amherst, Amherst, 01003, MA, USA}

\affiliation{Theoretical Sciences Visiting Program, Okinawa Institute of Science and Technology Graduate University, Onna, 904-0495, Japan}

\author{K. Staliunas}

\affiliation{Departament de Fisica i Enginyeria Nuclear, Universitat Politècnica de Catalunya, E-08222 Barcelona, Spain}

\affiliation{Institució Catalana de Recerca i Estudis Avançats, Passeig Lluis Companys 23, E-08010 Barcelona, Spain}

\author{Pankaj Kumar Mishra}
\affiliation{Department of Physics, Indian Institute of Technology Guwahati, Guwahati 781039, Assam, India}

\date{\today}
\begin{abstract} 
We explore the emergence of secondary long-wavelength instabilities in parametrically driven Bose-Einstein condensates in one- and two-dimensions. 
Periodic modulation of the interaction strength generates subharmonic Faraday patterns, which undergo successive instabilities 
for larger driving amplitudes. 
Employing dissipative Gross-Pitaevskii simulations along with Bloch-Floquet stability analysis, we find a 
long-wavelength modulation of the nonlinear Faraday state, involving the coupling of low-momentum excitations and neighboring
sidebands of the primary Faraday modes. 
Stronger driving amplitudes induce recurrent population exchange among the coupled momentum modes, followed by signatures of 
chaotic dynamics. 
We also demonstrate that a nine-mode Galerkin reduction captures the essential nonlinear mode
coupling underlying the secondary instability 
and the subsequent transition from stationary to
oscillatory dynamics.  
In two dimensions, competing longitudinal, transverse, oblique, and cross-roll instabilities give rise to stripe bending, transient square patterns, and tilted stripes. 
Our findings reveal how secondary instabilities and nonlinear mode competition dictate the stability and pattern formation of parametrically driven quantum fluids.
\end{abstract}

\flushbottom

\maketitle

\section{Introduction}

Parametric forcing has emerged as a powerful and widely exploited mechanism for generating spatially ordered structures, and in general pattern formation, in far from equilibrium many-body systems~\cite{Cross1993,Cross2009}.   
A paradigmatic manifestation of parametric excitation is the Faraday instability~\cite{Faraday1831}. 
Here, periodic modulation of a system parameter resonantly amplifies collective excitations, giving rise to spatially periodic patterns exhibiting a subharmonic response and length scales dictated by the driving frequency and the dispersion relation~\cite{Faraday1831}. 
Since its pioneering observation in vertically vibrated fluids~\cite{DouadyEPL1988,DouadyJFM1990,ChristiansenPRL1992,EdwardsJFM1994}, this instability has been extensively investigated across diverse nonlinear wave systems~\cite{VanSaarloosPRL1995,Szwaj1998,Abe2007,StaliunasPRA2013,TarasovNC2016}. 
Beyond the mechanisms governing resonant pattern selection and nonlinear saturation, a fundamental question concerns
the dynamical stability of the resulting patterns. 
Indeed, the saturated Faraday state can itself become unstable under stronger driving, leading to additional competing spatiotemporal scales, defect formation, and eventually spatiotemporal chaos~\cite{TufillaroPRL1989,MilnerJFM1991,ChenPRE2002,Fauve_1989,DominoPRE2016,Douady_1989,ZhangPRL1995}.

Ultracold atomic gases, and in particular weakly interacting Bose-Einstein condensates (BECs) offer highly controllable platforms 
for investigating these phenomena in the quantum realm, 
owing to their coherent many-body dynamics and tunability of their interatomic interactions and external potential landscapes~\cite{bloch2008many,kevrekidis2004pattern,mistakidis2023few}. 
Indeed, periodic modulation of the trapping potential~\cite{GarcaRipoll1999,Staliunas2004,Nicolin2007} or the interaction strength via Feshbach resonances~\cite{Staliunas2002,FRM} enables the selective parametric excitation of collective
modes.  
These protocols have led to the experimental observation of Faraday patterns in elongated quasi one-dimensional condensates~\cite{Engels2007,Smits_2018,nguyen2019parametric} and two-dimensional (2D) geometries~\cite{kwon2021spontaneous}, but also the realization of diverse nonequilibrium phenomena, including Bose fireworks~\cite{clark2017collective,fu2018density},  persistent matter-wave lattices~\cite{fujii2024stable,liebster2025observation} and dynamically generated supersolid structures~\cite{liebster2025supersolid}. 
Moreover, studies of driven ring condensates have elucidated resonant mode selection, and demonstrated the utility of reduced momentum-mode descriptions~\cite{Zhu2019,MannaPRA2026}.
Parametric excitation has also been explored in binary~\cite{Chen2019,Balaz2012,maity2020parametrically,Zhang2022}, spinor~\cite{kargudri2025faraday}, and dipolar condensates~\cite{Nath2010,Lakomy2012,Vudragovi2019},
as well as in Bose-Fermi mixtures~\cite{Abdullaev2013}, where additional collective excitation branches and interaction channels enrich the ensuing dynamics.

Despite these advances, the stability of parametrically generated density patterns beyond their nonlinear saturation is comparatively unexplored in quantum fluids. 
Of particular interest are secondary instabilities, which develop on a nonlinear, spatiotemporally periodic background~\cite{ZhangPRL1995}, in sharp contrast to the primary Faraday instability involving the resonant amplification of Bogoliubov excitations of an initially homogeneous condensate~\cite{Staliunas2002,kwon2021spontaneous}.  
In classical settings, secondary instabilities arising from the coupling between finite-wavelength patterns and slowly varying collective degrees-of-freedom have been extensively investigated, particularly in connection with the emergence of spatiotemporal chaos~\cite{Cross1993,Cox_2007}. 
In this context, stationary and oscillatory secondary modulations, competition between distinct spatial configurations, and recurrent transitions between ordered and disordered states have been reported~\cite{DaudetEL1995,Vega2004,Frumkin2023}.
Natural questions that arise are: i) whether similar instabilities can appear in parametrically driven
condensates, ii) which collective excitations are responsible for their onset and iii) how nonlinear mode coupling determines their evolution. 
These questions are particularly timely due to recent experimental observations in driven BECs. 
These include the breakdown of regular Faraday patterns under strong driving~\cite{Engels2007,nguyen2019parametric}, the nonlinear stabilization of 2D square-lattice
patterns~\cite{liebster2025observation}, and the emergence of supersolid-like sound modes~\cite{liebster2025supersolid} all underscoring the role of collective excitations and their interactions.  
To elucidate the origin and formation of secondary instabilities
of Faraday patterns, we employ a one-dimensional (1D) BEC under monochromatic modulation of the interatomic interactions, while incorporating dissipative features associated with finite temperature effects~\cite{Cockburn_diss}.

Starting from the weakly interacting homogeneous condensate state, we establish the formation of a subharmonic nonlinear Faraday state due to the primary parametric instability. 
We find that it becomes unstable to long-wavelength modulations beyond a critical driving amplitude manifesting the emergence of the secondary instability which has been previously studied in classical fluids~\cite{ZhangPRL1995,DaudetEL1995}. 
A Bloch-Floquet stability analysis unveils that the onset of the secondary instability occurs at the longest modulation wavelength supported by the system and involves the coupling of low-momentum excitations and neighboring sidebands of the primary Faraday modes. 
Interestingly, we show that an increasing driving amplitude yields a transition from stationary to oscillatory long-wavelength modulations of the Faraday density pattern, reminiscent of a Neimark-Sacker bifurcation~\cite{kuznetsov2008neimark} and being characterized by recurrent population exchange among the coupled momentum modes. 
It is also demonstrated that larger system sizes narrow the stability interval of the Faraday pattern, 
while stronger dissipation shifts the onset of the secondary instability toward larger
driving amplitudes. 

We develop a nine-mode Galerkin reduced model which qualitatively reproduces the transition from stationary to oscillatory secondary dynamics and adequately captures the nonlinear mode coupling, thus generalizing previous results on the primary instability~\cite{Zhang2020,liebster2025observation,MannaPRA2026}. 
Furthermore, we argue that stronger driving eventually leads to irregular density modulations and spectral broadening, suggesting entrance to chaotic dynamics.  
Finally, we explicate that in 2D, despite the dominance of the longitudinal instability at the linear level, nonlinear competition with transverse, oblique, and cross-roll instabilities gives rise to stripe bending, transient square-lattice patterns, and tilted stripes separated by domain walls.

Our work is organized as follows. 
In Sec.~\ref{sec:model}, we introduce the parametrically driven GPE model with dissipation and characterize the primary parametric instability. 
Section~\ref{sec:SI} addresses the dynamical formation of secondary long-wavelength modulations on top of the Faraday state using the dissipative GPE, and Sec.~\ref{sec:bloch_floquet} discusses their origin by employing a Bloch-Floquet stability analysis. 
In Sec.~\ref{sec:mode_dynamics}, we develop a reduced few-mode description based on the Galerkin model. 
Section~\ref{sec:nonlinear_regime} elaborates on the associated bifurcations and compares the nonlinear response between the dissipative GPE and the reduced approach.   
Section~\ref{sec:SI_2D} unravels the manifestation of secondary dynamics in 2D  where additional instability channels are present.
Section~\ref{sec:conlusion} summarizes our results and discusses future perspectives. 
Appendix~\ref{sec:appendix} elucidates the dependence of the secondary instability on system size and dissipation strength.

\section{Mean-field description and primary parametric instability}
\label{sec:model}

Below, we first introduce the mean-field dissipative GPE description of a 1D BEC subjected to periodic modulation of the interatomic interactions. 
We then perform linear stability analysis of the homogeneous condensate state to determine the primary parametric instability threshold and the characteristic wavelength of the emerging spatially periodic density modulation, known as the Faraday pattern. 
The nonlinear saturation of the primary instability, gives rise to a finite amplitude  Faraday pattern exhibiting periodicity in both space and time. 
Importantly, the subsequent destabilization of this nonlinear Faraday pattern by long-wavelength perturbations underlies secondary instabilities that constitute the central topic of our study. 

\subsection{Parametrically driven condensate}

We consider a BEC under strong transverse confinement restricting the atomic motion to the longitudinal $x$-direction~\cite{Romero_Per}. 
Across the latter, periodic boundary conditions, i.e. $\psi(x+L,t)=\psi(x,t)$, are imposed, with $L$ denoting the system size~\cite{SmyrnakisPRA2010,PoloPRL2019}. 
This geometry can be experimentally implemented using digital micromirror devices~\cite{navon2021quantum,tamura2026direct}. 
The effective 1D interaction strength is periodically modulated, through the 3D $s$-wave scattering length, according to  
$g(t)=g_0\left[1+2\alpha\cos(2\omega_D t)\right]$
where $g_0$ denotes the mean interaction strength, 
$\alpha$ is the dimensionless modulation amplitude and $2\omega_D$ represents the driving frequency. 
Recall that the 3D $s$-wave scattering length can be tuned by means of Feshbach resonances~\cite{Kohler_FR,Chin_FR} and confinement induced resonances~\cite{Olshanii_confinement}. 
Within the mean-field approximation, the 1D condensate dynamics is described by the parametrically driven GPE~\cite{Staliunas2002}
\begin{align}
i\,\partial_t\psi
&=(1-i\gamma)
\left[
-\partial_x^2\psi-\psi+|\psi|^2\psi
\right]
\notag\\
&\quad
+2\alpha\cos(2\omega_D t)\,|\psi|^2\psi,
\label{eq:GPE}
\end{align}
where $\gamma$ is a phenomenological damping coefficient that accounts for dissipative effects arising from the
coupling of the condensate to the thermal cloud at finite temperatures~\cite{Proukakis_2008,Yan_diss,Cockburn_diss}. 
Below, we mainly use $\gamma=0.03$~\cite{ChoiPRA1998,Tsubota}, and the dependence of the secondary instability on the damping strength is discussed in Appendix~\ref{sec:appendix}.
We note that secondary instability itself does not rely on dissipation i.e. for $\gamma=0$ the long-wave sidebands of the stripe still grow.  Without dissipation, however, the
stripe has no range of stability and the instability does not saturate \cite{Staliunas2002}.
To simulate the driven dynamics of Eq.~\eqref{eq:GPE} we deploy a split-step pseudo-spectral method~\cite{yang2010,barenghi2026quantum} on a periodic domain of length $L=32\lambda_{\mathrm F}$, see also Eq.~(\ref{eq:resonant_wavenumber}). 
We employ dimensionless units in which length, time, and density are measured in units of the healing length $\xi=\hbar/\sqrt{2m\mu}$, $\hbar/\mu$, and the unmodulated uniform density $n_0=\mu/g_0$, respectively. 
Here, $m$ is the atomic mass, $\mu$ is the chemical potential, and $g_0=2\hbar^2a_0/(ma_\perp^2)$ is the mean one-dimensional interaction strength, with $a_\perp$ denoting the transverse oscillator length. 
Accordingly, the chemical potential and the equilibrium density of the unmodulated homogeneous condensate are both unity in the adopted units. 

As a representative experimental setting, we consider a quasi-1D  $^{39}\mathrm{K}$ condensate with mean scattering length $a_0\simeq100a_B$, where $a_B$ is the Bohr radius, transverse confinement frequency $\omega_\perp=2\pi\times2 \mathrm{kHz}$, and chemical potential $\mu/h=300,\mathrm{Hz}$~\cite{RoatiPRL2007,Salomon2014,viermann2022quantum}.
In the absence of spatial perturbations, the condensate initially prepared at its equilibrium  density may remain spatially uniform  despite the periodic modulation of the interaction strength.  
In particular, Eq.~\eqref{eq:GPE} admits the homogeneous solution 
\begin{equation}
\psi_{\mathrm h}(t)=
\exp\left[
-i\frac{\alpha}{\omega_D}
\sin(2\omega_D t)
\right],\label{eq:homo_sol}
\end{equation}
for which $|\psi_{\mathrm h}(t)|^2=1$. 
Thus, the interaction modulation triggers a periodic evolution of the wave function phase, while leaving the condensate density unchanged. 
Instead, spatial density undulations appear through the parametric amplification of finite wavenumber Bogoliubov excitations, as discussed below. 

\begin{figure}[!htp]
\centering
\includegraphics[width=1\linewidth]{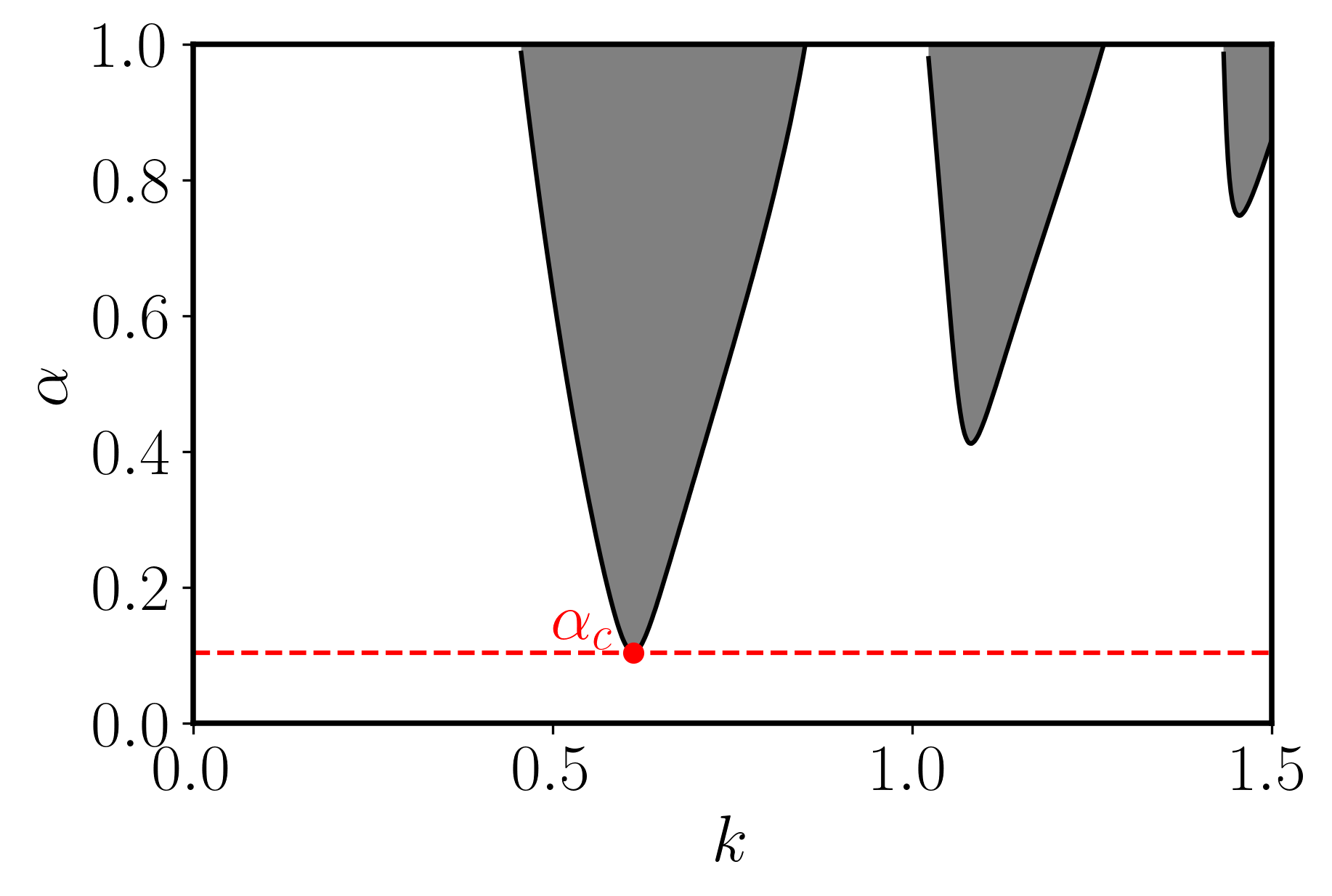}
\caption{Floquet instability diagram visualizing the resonance tongues of the 
homogeneous condensate, with $\gamma=0.03$, subjected to periodic interaction modulation characterized by $\omega_D=0.3\pi$. The shaded regions delineate the  parameter regimes in the $(\alpha,k)$ plane where the homogeneous condensate is dynamically unstable.  
The horizontal dashed red line marks the onset of the primary parametric instability appearing at $\alpha_C \approx 0.1038$.}
\label{fig:mathieu_gpe}
\end{figure}

\subsection{Primary parametric instability of the uniform condensate}
\label{sec:primary_instability}

To determine the onset of spatial pattern formation, we examine the linear stability of the homogeneous condensate [Eq.~(\ref{eq:homo_sol})] against infinitesimal spatial perturbations in order to infer whether they  
remain bounded or grow exponentially following periodic interaction modulation. 
For this reason, we employ the ansatz~\cite{Nicolin2007}
\begin{equation}
\psi(x,t)=\psi_{\mathrm h}(t)
\left[1+(u(t)+iv(t))\cos(kx)\right],
\end{equation}
where $u(t)$ and $v(t)$ denote the real and imaginary parts of the perturbation amplitude, respectively, and $k$ is its wavenumber. 
Substituting this ansatz into the GPE [Eq.~\eqref{eq:GPE}], and linearizing with respect to $u(t)$ and $v(t)$ 
yields two coupled first-order differential equations. 
Eliminating the phase fluctuation amplitude $v(t)$, we obtain 
the damped Mathieu equation~\cite{Staliunas2002,EdwardsJFM1994} governing the density 
fluctuation amplitude $u(t)$,
\begin{align}
\ddot u + 2\gamma(k^2+1)\dot u
+
\left[
(1+\gamma^2)\Omega^2
+4\alpha k^2\cos(2\omega_D t)
\right]u=0.
\label{eq:mathieu}
\end{align}
Here, $\Omega(k)=k\sqrt{k^2+2}$
is the Bogoliubov dispersion relation 
of the homogeneous condensate in the absence of driving and damping. 
Apparently, Eq.~\eqref{eq:mathieu} describes a parametrically driven, damped oscillator whose stability is governed by the interplay between  periodic modulation and dissipation. 

According to Floquet theory, Eq.~\eqref{eq:mathieu} features 
a series of resonance tongues centered approximately around the resonance condition
\begin{equation}
\Omega(k)\simeq n\omega_D,\qquad n=1,2,\ldots,
\end{equation}
with $n$ labeling the resonance order~\cite{KovacicAMR2018}. 
Of particular interest here is the lowest-order resonance ($n=1$), associated with the parametric excitation of pairs of counterpropagating Bogoliubov modes at wave-numbers $\pm k_F$.
The resonant wave-number, determined by $\Omega(k_F)=\omega_D$, reads
\begin{equation}
k_F=\sqrt{-1+\sqrt{1+\omega_D^2}}.\label{eq:resonant_wavenumber}
\end{equation}
The interference of these counterpropagating excitations gives rise to a standing-wave density modulation exhibiting a subharmonic response at frequency $\omega_D$, with spatial wavelength $\lambda_F=2\pi/k_F$ and temporal period $T_F=2\pi/\omega_D$.
In the presence of damping, amplification occurs only when the interaction modulation amplitude exceeds a finite threshold. 
The resulting instability regions, obtained from Floquet analysis~\cite{KovacicAMR2018,MannaPRA2026}, are shown in Fig.~\ref{fig:mathieu_gpe} for $\gamma=0.03$ and $\omega_D=0.3\pi$. 
The shaded regions indicate the unstable parameter regions, while the horizontal dashed red line identifies the primary instability threshold, $\alpha_C \approx 0.1038$. 
Below this threshold, perturbations remain bounded and the homogeneous condensate is stable, while for $\alpha > \alpha_C$, the resonant finite wave-number mode becomes exponentially amplified, 
leading to the spontaneous nucleation of spatially periodic density undulations, i.e.,
Faraday patterns. 

\begin{figure*}[!htb]
\centering
\includegraphics[width=\linewidth]{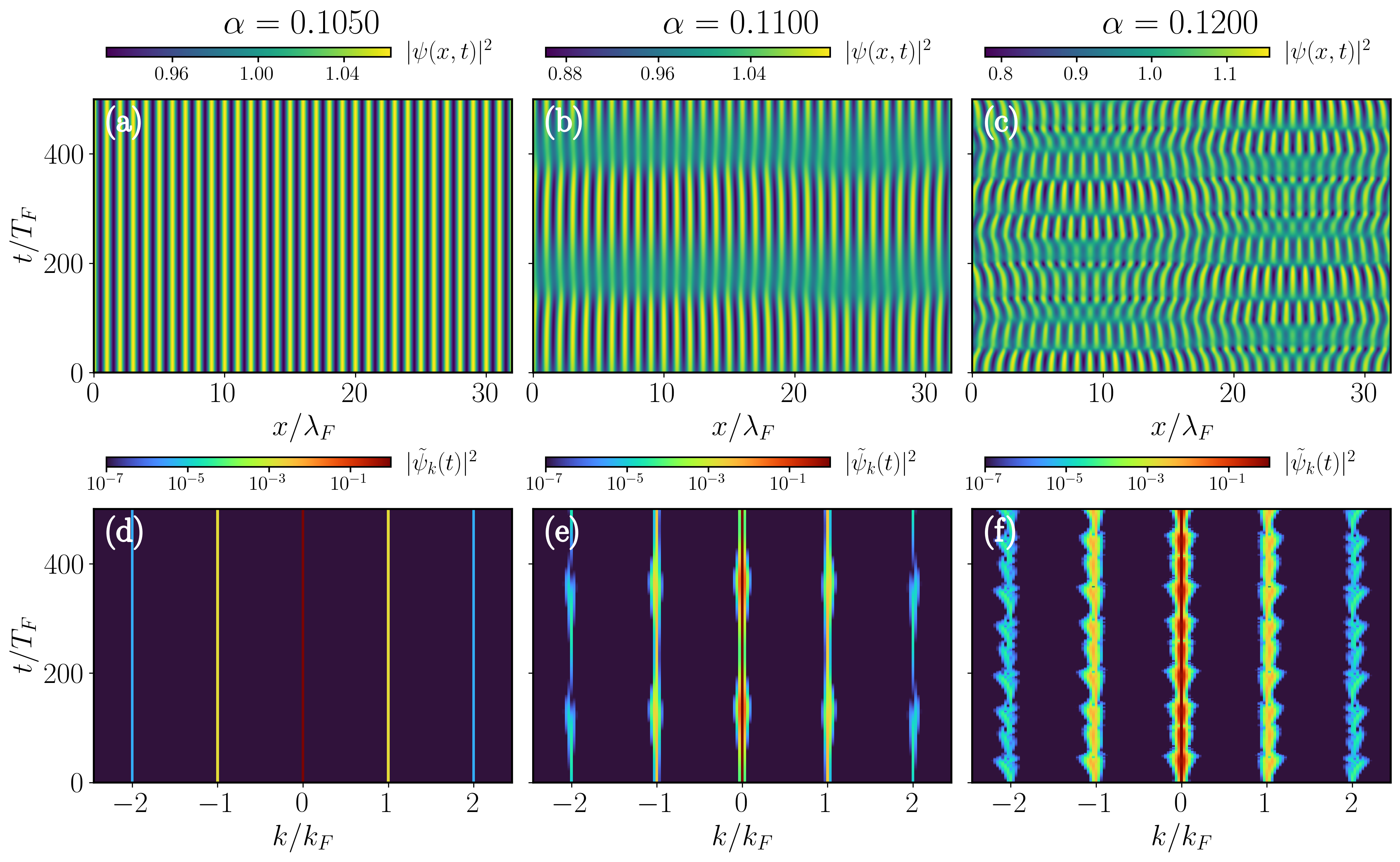}
\caption{(a)-(c) Density evolution, $\abs{\psi(x,t)}^2$, and (d)-(f) the corresponding momentum distribution $\abs{\tilde{\psi}_k(t)}^2$ for different modulation amplitudes $\alpha$ (see legends). 
Both quantities are sampled stroboscopically at intervals of one Faraday period $T_F$ after the initial transient. 
We observe the formation of a regular Faraday density wave  [panels (a), (d)], the generation of long-wavelength density modulations accompanied by the population of low-momentum modes and neighboring sidebands of the primary Faraday modes [panels (b), (e)], and prominent spatiotemporal undulations associated with spectral broadening at 
[panels (c), (f)]. 
In all panels, $L=32\lambda_F$, $\gamma=0.03$, and $\omega_D=0.3\pi$, with $k_F=0.61167$ and $T_F=6.6667$.  
}
\label{fig:rho_alpha_scan}
\end{figure*}

Beyond the linear regime, the interplay of nonlinear interactions, parametric driving, and dissipation leads to the saturation of the primary instability and the formation of a finite-amplitude density wave, periodic in both space and time. 
We refer to this nonlinear condensate state as the Faraday stripe, denoted by $\psi_s(x,t)$. 
However, the nonlinear saturation of the primary instability does not guarantee the dynamical stability of the ensuing state. 
As we demonstrate in the following sections, increasing the interaction modulation amplitude beyond a secondary threshold $\alpha_{C2}>\alpha_C$ renders the Faraday stripe unstable against long-wavelength perturbations with wave-numbers $q\ll k_F$. 
In momentum space, this instability manifests as the emergence of low-momentum excitations and sidebands around the primary Faraday modes at $\pm k_F$, while in real space it gives rise to spatial variations of the density and local wavelength of the Faraday pattern. 
Importantly, unlike the primary parametric instability of the homogeneous condensate, the secondary instability develops on a nonlinear, spatiotemporally periodic background, necessitating a combined Bloch-Floquet stability analysis discussed in Sec.~\ref{sec:bloch_floquet}.

\section{Secondary instability of the Faraday stripe}
\label{sec:SI}

Having established the conditions for the primary parametric instability of the homogeneous condensate, we next examine the generation of secondary instabilities of the nonlinear Faraday state upon increasing the interaction modulation amplitude, $\alpha$. 
Such instabilities have been previously reported in classical Faraday-wave systems~\cite{DaudetEL1995,Kucher_2025}, giving rise to additional spatial and temporal scales beyond those associated with the primary parametric resonance.  Motivated by these observations, we focus on the emergence of long-wavelength collective excitations in a parametrically driven BEC and their coupling to the primary Faraday modes. 
To elucidate the nature of these excitations and the associated nonlinear dynamics, we monitor the density distribution of the condensate and its momentum space representation.

The condensate is initialized in a weakly perturbed homogeneous state 
\begin{equation}
\psi(x,0)
=\psi_{\mathrm h}
\left[
1+\epsilon_{\mathrm F}\cos(k_Fx)
+\epsilon_{\mathrm n}\eta(x)
\right],
\end{equation}
where $\epsilon_{\mathrm F}=2\times10^{-3}$, $\epsilon_{\mathrm n}=2\times10^{-4}$, whilst $\eta(x)$ represents complex Gaussian white noise. 
This weak perturbation at the resonant wave-number $k_F$ facilitates the formation of the primary parametric instability, and $\eta(x)$ 
enables the growth of additional unstable modes without explicitly selecting a secondary modulation wave-number. 
Moreover, unless stated otherwise, below we consider a driving frequency $\omega_D=0.3\pi$.

Figure~\ref{fig:rho_alpha_scan} illustrates the spatiotemporal evolution of the condensate density, $n(x,t)=\abs{\psi(x,t)}^2$ and its corresponding momentum distribution, $\abs{\tilde{\psi}_k(t)}^2 =
(1/L^2) \abs{\int_0^L dx\,e^{-ikx}\psi(x,t)}^2$,
for increasing modulation amplitude $\alpha$. 
To resolve the slow collective dynamics associated with the secondary destabilization of the Faraday state, we sample both the condensate density and the momentum distribution stroboscopically at intervals of $T_F$, following an initial transient during which the primary instability saturates. 
This sampling procedure suppresses the intrinsic periodic evolution of the underlying Faraday state, allowing us to isolate its slower spatiotemporal modulations.

For $\alpha< \alpha_C$, the condensate remains essentially homogeneous, since the parametric amplification of Bogoliubov excitations is insufficient to overcome dissipation. 
In contrast, when $\alpha> \alpha_C$, the resonantly excited modes grow and eventually saturate establishing a finite-amplitude standing density wave. 
This behavior can be readily seen in Fig.~\ref{fig:rho_alpha_scan}(a), where the condensate exhibits a spatially periodic density modulation characterized by a uniform wavelength and a time-independent density pattern in the stroboscopic representation. 
The corresponding momentum distribution [Fig.~\ref{fig:rho_alpha_scan}(d)] is dominated by the zero momentum condensate mode and the primary Faraday modes located at $k=\pm k_F$, along with their higher harmonics. 
The negligible population of neighboring momentum modes indicates that the condensate dynamics is predominantly governed by the primary parametric resonance. 
In this parameter regime, the nonlinear Faraday state persists throughout the evolution without appreciable long-wavelength modulations.

A qualitatively different dynamical response emerges for larger modulation amplitude to $\alpha=0.11$. 
Indeed, it turns out that the spatial periodicity of the primary Faraday density wave is no longer uniform across the condensate [Fig.~\ref{fig:rho_alpha_scan}(b)].  
Instead, a long-wavelength modulation develops manifested by the spatial and temporal variations of both the local wavelength and the density of the underlying Faraday pattern. 
Interestingly, the characteristic timescale of these spatiotemporal variations exceeds the Faraday period $T_F$, suggesting the emergence of slow collective dynamics superimposed on the primary subharmonic response. 
The coexistence of these different spatial and temporal scales constitutes a characteristic feature of the secondary instability dynamics. 
To understand the origin of the aforementioned modulations, we express the condensate density at a fixed phase of the periodic driving as $n(x,t) \approx \bar{n}(x,t)+A(x,t) \cos[k_Fx+\varphi(x,t)]$, where $\bar{n}(x,t)$, $A(x,t)$, and $\varphi(x,t)$ denote the slowly varying background density, amplitude, and spatial phase of the Faraday density wave, respectively. 
Spatial variations of $A/\bar{n}$ account for modulations of the density, while gradients of $\varphi$ give rise to variations of the local wave-number, $k_{\mathrm{loc}}=k_F+\partial_x\varphi$. 
Accordingly, the spatiotemporal density configurations observed in Fig.~\ref{fig:rho_alpha_scan}(b) can be interpreted in terms of coupled amplitude and spatial phase modulations of the underlying Faraday state.

Further insights into the origin of these modulations can be inferred from the momentum distribution depicted in Fig.~\ref{fig:rho_alpha_scan}(e). 
It becomes apparent that besides the primary Faraday modes at $\pm k_F$, appreciable populations develop in neighboring momentum sidebands and in the low-momentum sector.  
The contribution of these modes is consistent with the appearance of long-wavelength perturbations characterized by wave-numbers $q\ll k_F$. 
In particular, a modulation of the primary Faraday modes at \(\pm k_F\) with wave-number $q$ generates neighboring sidebands at $\pm(k_F+q)$ and $\pm(k_F-q)$, while the population of modes at $\pm q$ reflects the development of an additional spatial scale characterized $\lambda_q=2\pi/q \gg \lambda_F$. 
The temporal variation of these mode populations suggests a dynamical coupling between the primary Faraday excitations and the modes associated with their long-wavelength modulation.  
Thus, the emergence of additional momentum components provides a complementary momentum-space signature of the spatial restructuring of the condensate density.

\begin{figure*}[!htp]
\centering
\includegraphics[width=\linewidth]{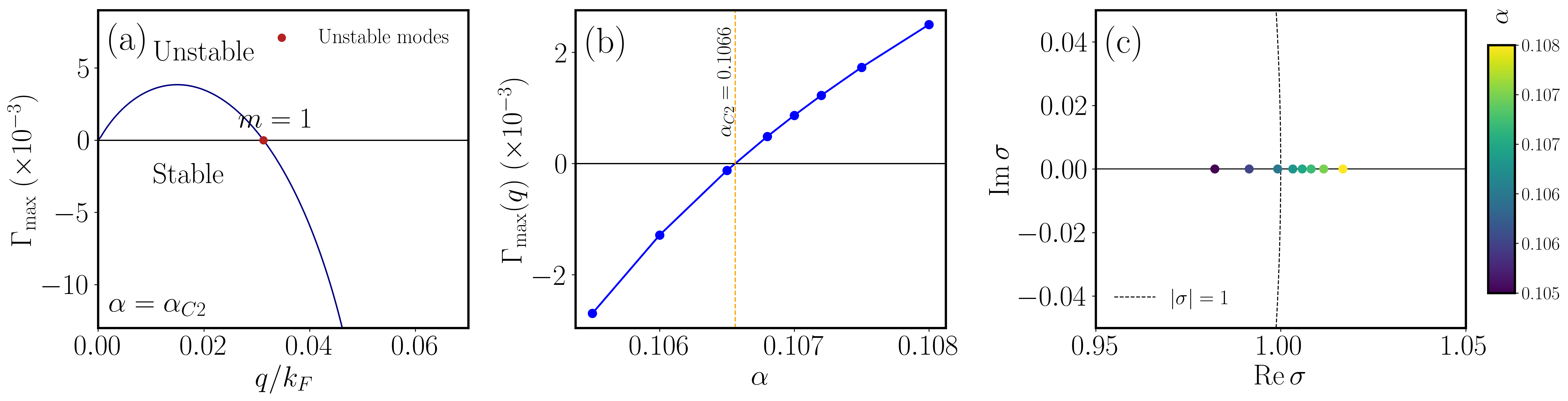}
\caption{(a) Leading Floquet growth rate $\Gamma_{\max}(q)$ [see also Eq.~(\ref{eq:growth_rates})] of the Faraday state as a function of the Bloch wave-number $q$ at the secondary instability threshold $\alpha=\alpha_{C2}$. 
The solid curve corresponds to continuously varying $q$, while the lowest nonzero accessible wave-number
$q_1=2\pi/L$ becomes marginally stable (red marker). 
(b) Dependence of $\Gamma_{\max}(q_1)$ on the modulation amplitude $\alpha$. 
The zero crossing designates the secondary instability threshold $\alpha_{C2} \approx 0.1066$, separating exponentially decaying ($\Gamma_{\max}<0$) and growing ($\Gamma_{\max}>0$) perturbations. 
(c) Trajectory of the leading Floquet multiplier $\sigma_{\max}$ in the complex plane $(\mathrm{Re}\,\sigma_{\max},\mathrm{Im}\,\sigma_{\max})$ for distinct values of $\alpha$ (see colormap). 
The crossing of the unit circle (dashed curve) via $\sigma_{\max}=+1$ signifies the onset of the  stationary instability.
Other parameters used correspond to $L=32\lambda_F$, $\gamma=0.03$, and $\omega_D=0.3\pi$.}
\label{fig:bloch_floquet}
\end{figure*}

These features are indicative of a secondary instability of the nonlinear Faraday state. 
In contrast to the primary parametric resonance, which amplifies finite wave-number Bogoliubov excitations of the homogeneous condensate, the secondary instability involves the growth of long-wavelength perturbations on top of an already spatially and temporally periodic condensate background. 
Accordingly, the relevant excitations can no longer be characterized as independent Bogoliubov modes of a homogeneous condensate but rather as coupled momentum components separated by integer multiples of $k_F$ giving rise to the observed spatial periodicity of the nonlinear background. 
This coupling scheme allows to interpret the simultaneous emergence of low-momentum excitations and momentum sidebands surrounding the primary Faraday modes. 

Further increasing the interaction modulation amplitude to $\alpha=0.12$, yields a more prominent secondary dynamics. 
The condensate exhibits a more complex spatiotemporal density configuration [Fig.~\ref{fig:rho_alpha_scan}(c)] accompanied by a broadening of the momentum distribution [Fig.~\ref{fig:rho_alpha_scan}(f)], with appreciable populations developing over an extended momentum range around the primary Faraday modes, their higher harmonics, and in the low-momentum sector. 
The progressive population of additional momentum modes indicates the importance of the aforementioned nonlinear mode coupling. 
These observations suggest that a larger $\alpha$ allows to access distinct dynamical regimes, ranging from regular subharmonic density waves to more complex spatiotemporal condensate configurations involving multiple coupled momentum modes. 
While the emergence of such spatiotemporal modulations bears similarities to secondary
instabilities reported in classical Faraday-wave systems~\cite{DaudetEL1995,Kucher_2025}, the momentum distribution offers complementary insights into the collective excitations participating in the ensuing non-equilibrium dynamics.

From the above discussion it becomes evident that the GPE dynamics unveils the build-up of long-wavelength density undulations. 
However, the identification of the instability threshold and the character of the unstable collective excitations requires a linear stability analysis of the nonlinear Faraday state. 
As such, in the next Section we employ a combined Bloch-Floquet analysis that incorporates the spatial and temporal periodicity of this state.

\section{Bloch-Floquet stability of  Faraday stripe}
\label{sec:bloch_floquet}

To identify the onset and the origin of the secondary instability, we perform a linear stability analysis of the
nonlinear Faraday state utilizing a combined Bloch-Floquet framework~\cite{Cox_2007,Kumar_2015}. 
Specifically, we first construct the background solution $\psi_s(x,t)$ by solving the GPE [Eq.~(\ref{eq:GPE})] in a periodic domain of length $\lambda_F=2\pi/k_F$. 
Restricting the dynamics to a single spatial period retains the nonlinear harmonics of the primary Faraday modes and  excludes long-wavelength modulations.  
After initial transient, the resulting saturated state 
satisfies $\psi_s(x+\lambda_F,t)=\psi_s(x,t)$ being time-periodic with period $T_F$ up to a global phase. We continue the time evolution until the stroboscopic solution repeats itself up to a global phase,
with a relative deviation smaller than $10^{-11}$ between
successive periods.  It should be noted that since the calculation is restricted to a single Faraday wavelength and the solution is periodic in time, the direct time evolution provides a consistent way to obtain the saturated periodic state relevant to our stability analysis. The stringent convergence criterion of $10^{-11}$ ensures that the stroboscopic solution has conserved to the desired periodic state, upto global phase.  The resulting converged periodic solution
$\psi_s(x,t)$ is then used as the background state for the
subsequent stability analysis.
To examine the stability of this state, we introduce a weak perturbation of the condensate wave function 
\begin{equation}
\psi(x,t)=\psi_{\mathrm s}(x,t)+\delta\psi(x,t),
\end{equation}
where $|\delta\psi|\ll|\psi_{\mathrm s}|$. 
Linearizing the GPE around $\psi_s(x,t)$ results in the Bogoliubov-de Gennes (BdG) equations describing the coupled evolution of $\delta \psi$ and $\delta \psi^*$. 
Owing to the spatial periodicity of the background, the perturbations can be classified according to their Bloch quasimomentum $q$. 
Each Bloch sector comprises coupled Fourier components with wave-numbers $q+nk_F$ and their counterparts at $-q-nk_F$, such that
\begin{align}
\delta\psi(x,t)
=&\, e^{iqx}\sum_n u_n(t)e^{ink_Fx}
\nonumber\\
&+e^{-iqx}\sum_n v_n^*(t)e^{-ink_Fx}.
\label{eq:eta_fourier_full}
\end{align}
where $u_n(t)$ and $v_n(t)$ denote the particle- and hole-like Fourier amplitudes, respectively, with $n\in\mathbb{Z}$. 
The spatial periodicity of the Faraday state couples Fourier components separated by integer
multiples of $k_F$. 
Consequently, the long-wavelength sectors $q\ll k_F$ accommodate the low-momentum
components at $\pm q$ and the neighboring sidebands at $\pm k_F\pm q$ observed in Sec.~\ref{sec:SI}.

For each Bloch quasimomentum $q$, the linearized dynamics reduces to a matrix equation 
\begin{equation}
\dot{\mathbf X}_q=\mathbf L_q(t)\mathbf X_q,
\qquad
\mathbf L_q(t+T_F)=\mathbf L_q(t),
\label{eq:floquet_ode}
\end{equation}
where $\mathbf X_q=
(\ldots,u_{-1},u_0,u_1,\ldots,
\ldots,v_{-1},v_0,v_1,\ldots)^T$. 
The matrix $\mathbf L_q(t)$ is periodic with the Faraday period $T_F$, since its coefficients 
are determined by the time-periodic Faraday background $\psi_s(x,t)$ and the interaction modulation. 

To assess the stability of the Bloch modes, we study their time-evolution over one Faraday period $T_F$. 
Introducing the fundamental matrix $\Phi_q(t)$ which satisfies
\begin{equation}
\dot{\mathbf\Phi}_q(t)
=\mathbf L_q(t)\mathbf\Phi_q(t),
\qquad
\mathbf\Phi_q(0)=\mathbf I, 
\end{equation}
it is possible to obtain the monodromy matrix 
$\mathbf M_q=\mathbf\Phi_q(T_F)$, whose eigenvalues $\sigma_j(q)$ (known as the Floquet multipliers) 
and eigenvectors $W_j(q)$ 
determine the stability and structure of the collective excitations, respectively.
The magnitude of each Floquet multiplier quantifies the amplification or attenuation of the corresponding collective excitation over one Faraday period, with a growth rate
\begin{equation}
\Gamma_j(q)=\frac{1}{T_F}\ln|\sigma_j(q)|.\label{eq:growth_rates}
\end{equation}
The nonlinear Faraday state is linearly unstable against perturbations with Bloch quasimomentum $q$ whenever the leading growth rate $\Gamma_{\max}(q)=\max_j\Gamma_j(q)$ is positive, 
or equivalently when at least one Floquet multiplier satisfies $\abs{\sigma_j(q)}>1$. 
For a condensate in a periodic domain of length $L$, the accessible Bloch quasimomenta are discretized as
$q_m=2\pi m/L$, with $m=0,1,2,\ldots$.
with inequivalent sectors restricted to the first Brillouin zone. 
Apart from the neutral modes associated with the global phase and spatial translation symmetries
at $q=0$, we are interested in the finite-$q$ excitations responsible for spatial modulations of the Faraday state. 
Figure~\ref{fig:bloch_floquet}(a) presents $\Gamma_{\max}(q)$ at the secondary instability threshold for $L=32\lambda_F$. 
The smallest nonzero wave-number, $q_1=k_F/32$, is the first to become unstable, while the higher accessible modulation wave-numbers remain damped. 
Thus, the initial secondary instability selects a collective excitation whose wavelength coincides with the system size and exceeds the primary Faraday wavelength.

The dependence of $\Gamma_{\max}(q_1)$ on the interaction modulation amplitude $\alpha$ is illustrated in Fig.~\ref{fig:bloch_floquet}(b). 
The growth rate increases with $\alpha$ and crosses zero at $\alpha_{C2} \approx 0.1066$, marking the onset of the secondary instability, in line with the GPE predictions.  
This threshold lies only slightly above that of the primary parametric instability, i.e.  
$\alpha_C \approx 0.1038$, indicating the existence of a narrow stability interval of the nonlinear Faraday state against long-wavelength perturbations for the considered system size.  
On the other hand, increasing the system size reduces $\alpha_{C2}$ by allowing perturbations with progressively smaller wave-numbers to develop, 
see Appendix~\ref{sec:appendix} for details.  
This finite-size dependence of  $\alpha_{C2}$ underscores the long-wavelength character of the secondary instability.

Additional information for the character of the secondary instability is extracted by the trajectory of the leading Floquet multiplier $\sigma_{\max}$ in the complex plane [Fig.~\ref{fig:bloch_floquet}(c)].   
The multiplier remains real and positive, crossing the unit circle through $\sigma_{\max}=+1$ at $\alpha=\alpha_{C2}$. 
This crossing signifies a stationary instability, whereby the long-wavelength perturbation grows without introducing an additional oscillation frequency into the underlying time-periodic Faraday state. Consequently, the oscillatory long-wavelength modulations observed at stronger driving
(Sec.~\ref{sec:SI}) occur beyond the onset of the secondary instability and emanate for the nonlinear condensate dynamics.

Summarizing, the Bloch-Floquet analysis establishes the onset and linear characteristics of the secondary
instability. 
However, understanding the subsequent evolution of the unstable excitations requires the involvement of the
nonlinear coupling among the momentum modes. 
To elucidate these processes, we next develop a reduced few-mode description of the driven condensate.

\begin{table}[!htp]
\centering
\setlength{\tabcolsep}{40pt}
\begin{tabular}{|c|c|}
\hline
$\boldsymbol{p}$ & $\boldsymbol{\langle \rho_p \rangle}$ \\ \hline
$q$       & $4.536\times10^{-3}$ \\ \hline 
$k_F$     & $2.936\times10^{-3}$ \\ \hline
$k_F+q$   & $3.336\times10^{-4}$ \\ \hline
$2q$      & $2.531\times10^{-5}$ \\ \hline
$2k_F$    & $1.878\times10^{-5}$ \\ \hline
$k_F-q$   & $1.595\times10^{-5}$ \\ \hline
\end{tabular}
\caption{Time-averaged populations (second column) of the dominant nonzero momentum modes (first column) obtained from
the GPE dynamics at $\alpha=0.11$, with $\gamma=0.03$ and $\omega_D=0.3\pi$. 
The primary Faraday wave-number is denoted by $k_F$, the wave-number of the leading
secondary instability is $q=2\pi/L$, while the system size is $L=32\lambda_F$.}
\label{tab:mode_population}
\end{table}

\section{Reduced few-mode description of the secondary dynamics}
\label{sec:mode_dynamics}

The selective population of momentum modes observed in Sec.~\ref{sec:SI}, together with the structure of the unstable Bloch sector analyzed in Sec.~\ref{sec:bloch_floquet}, motivates a reduced description of the secondary dynamics. 
This will allow to shed light on the nonlinear coupling between the primary Faraday modes and the collective excitations associated with their long-wavelength modulation. Table~\ref{tab:mode_population} provides the time-averaged populations of the majorly occupied momentum modes, $\langle\rho_p\rangle= \braket{ \abs{\tilde{\psi}_p(t)}^2}$, as predicted by the GPE dynamics at $\alpha=0.11$. 
Hereafter, we denote the wave-number of the leading secondary instability as $q\equiv q_1=2\pi/L$. 
The most populated finite-momentum modes are the long-wavelength components at $\pm q$, the primary Faraday modes at $\pm k_F$, and the upper sidebands at $\pm(k_F+q)$. 
The population of the upper sideband exceeds that of the lower sideband by
approximately a factor of $21$, uncovering a pronounced asymmetry in the secondary excitation spectrum. 
The relatively small populations of the higher harmonics at $2q$ and $2k_F$ suggest that the dominant nonlinear dynamics may be captured within a restricted set of momentum modes.

\begin{figure}[!htp]
\centering
\includegraphics[width=1\linewidth]{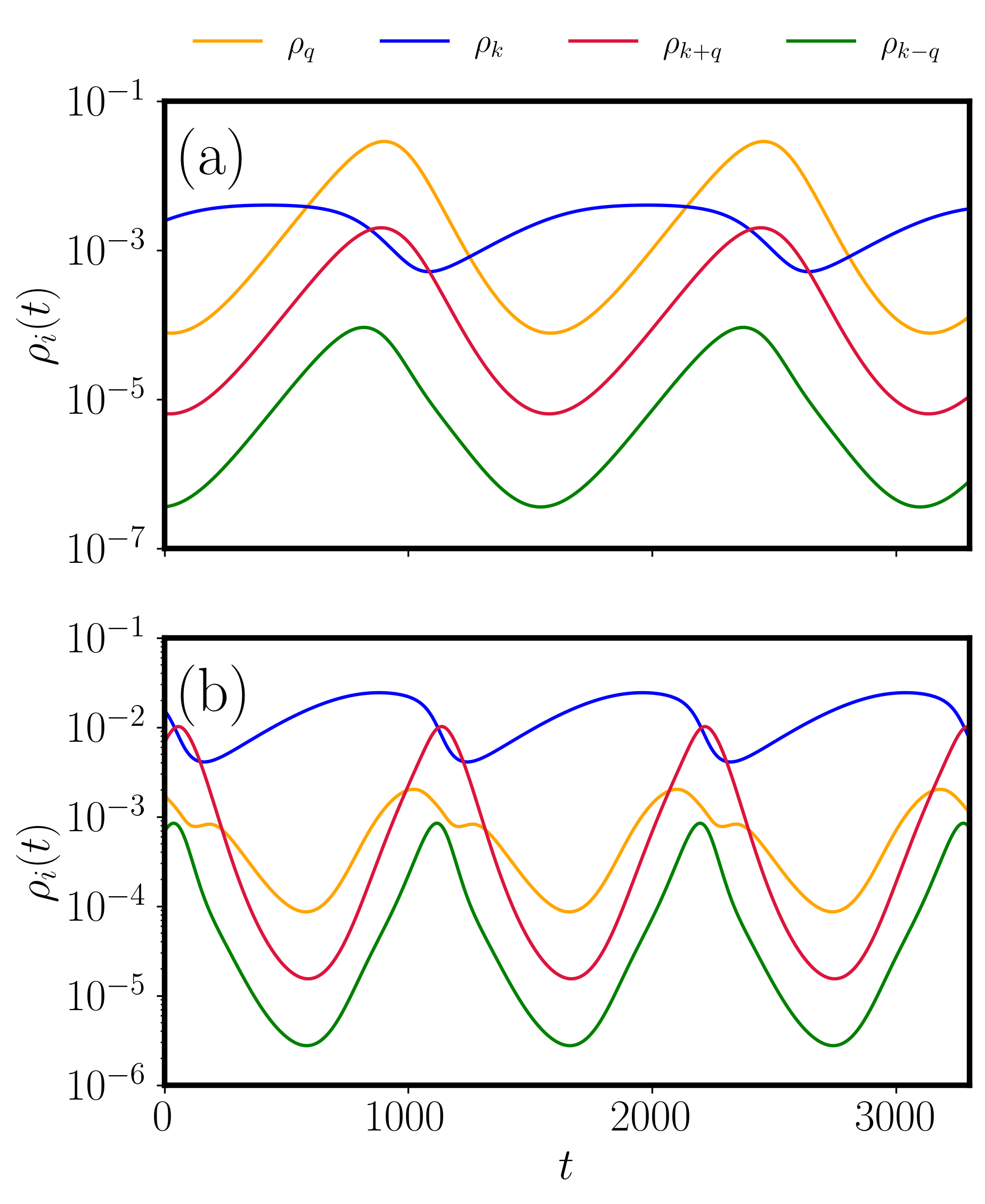}
\caption{Time-evolution of the populations of the long-wavelength mode $\rho_q$, the primary Faraday mode $\rho_{k_F}$, and the neighboring sidebands $\rho_{k_F\pm q}$ as predicted within (a) the full GPE and (b)  the nine-mode Galerkin model. 
The recurrent population exchange between the primary Faraday and the secondary modes, as well as the population asymmetry among the upper and lower sidebands are adequately captured by the reduced model which yields deviations in the oscillation periods and mode populations when compared to GPE dynamics. 
The populations are sampled stroboscopically at $T_F$-intervals after the secondary dynamics develops.  
The remaining system parameters are the same as in Fig.~\ref{fig:rho_alpha_scan}.}
\label{fig:9modeAlpha0.11}
\end{figure}

The time-evolution of these populations [Fig.~\ref{fig:9modeAlpha0.11}(a)] reveals their dynamical interplay. 
The recurrent growth and decay of the long-wavelength mode $\rho_q$ and the neighboring sidebands $\rho_{k_F\pm q}$ are accompanied by a decrease and subsequent recovery of the primary Faraday population at $\rho_{k_F}$.  
These out-of-phase oscillations suggest that the secondary dynamics is associated with a recurrent redistribution between the primary Faraday modes and the excitations underlying their long-wavelength
modulation. 

\begin{figure}[!htp]
\centering
\includegraphics[width=\columnwidth]{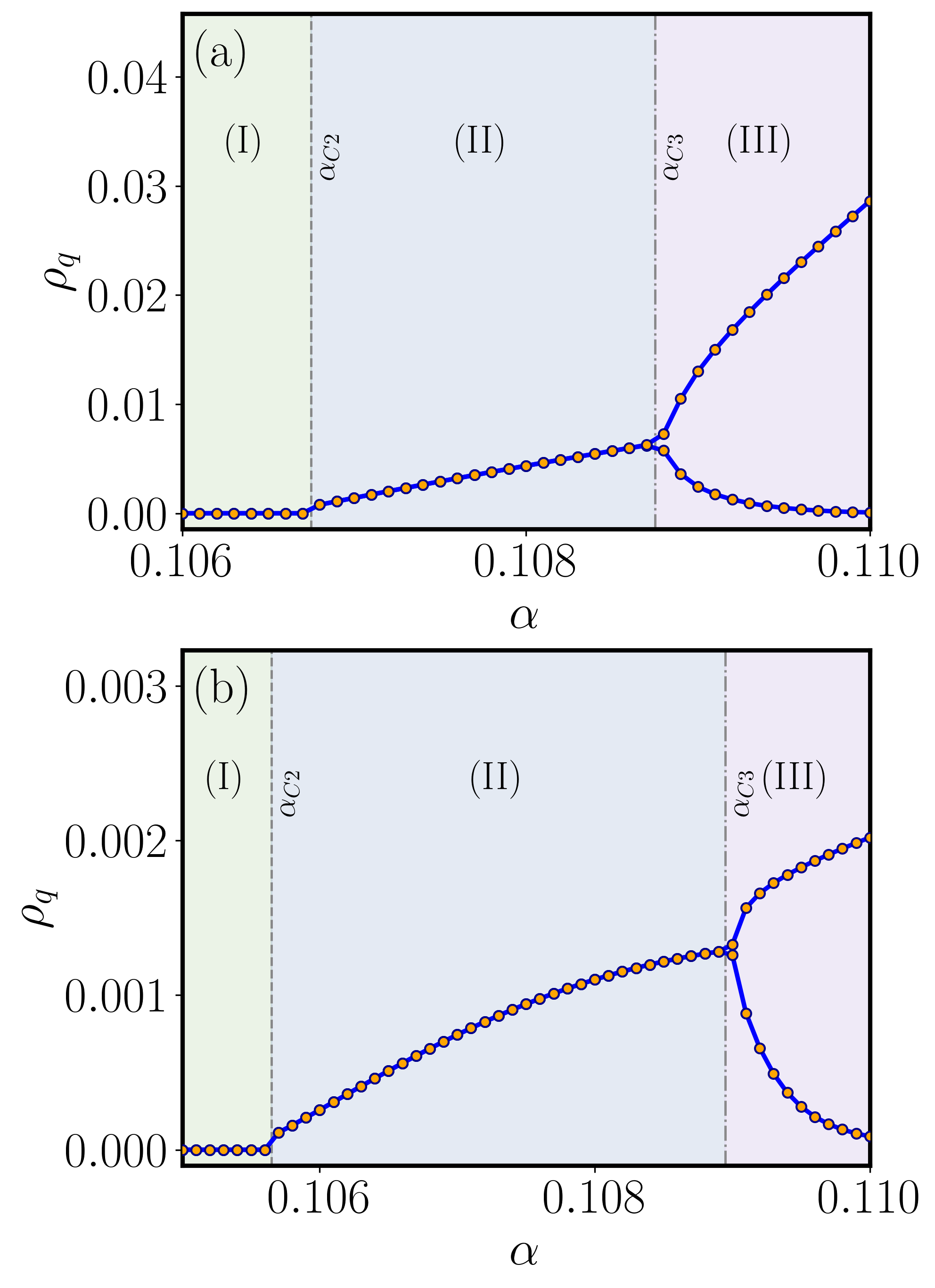}
\caption{Bifurcation diagrams depicting the maximum and minimum stroboscopic values of the long-wavelength mode population $\rho_q$ in terms of the interaction modulation amplitude $\alpha$, obtained from (a) the full GPE and (b) the nine-mode Galerkin model.
The critical amplitudes $\alpha_{C2}$ and $\alpha_{C3}$ delimit three dynamical response regimes. 
Namely, region (I) referring to an unmodulated Faraday state, (II) describing a stationary secondary modulation characterized by a finite $\rho_q$, and (III) corresponding to oscillatory secondary dynamics, i.e., of quasi-periodic evolution, manifested by the separation of the maximum and minimum branches of $\rho_q$.
In all panels, $\gamma=0.03$, $\omega_D=0.3\pi$, and $L=32\lambda_F$ with $q=2\pi/L$.}
\label{fig:alpha_regimes}
\end{figure}

\begin{figure*}[ht!]
\centering
\includegraphics[width=1\linewidth]{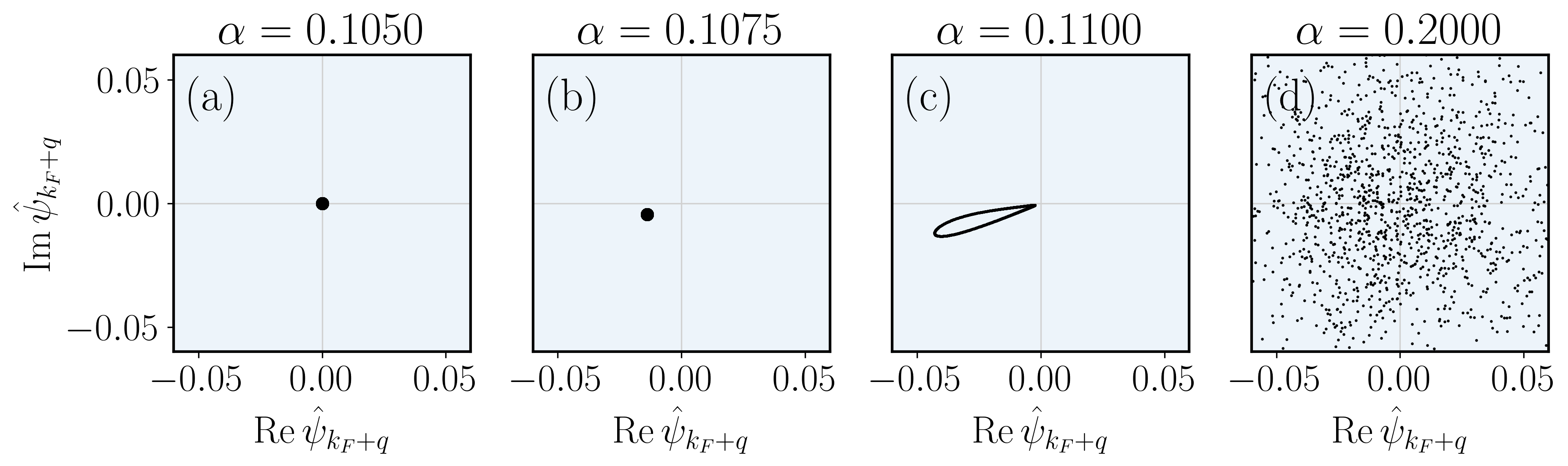}
\caption{Stroboscopic Poincar\'e sections in the complex plane ($\mathrm{Im}\,\hat\psi_{k_F-q}$,$\mathrm{Re}\,\hat\psi_{k_F+q}$) for various modulation amplitudes $\alpha$ (see legends). 
The transition from a fixed point at the origin [panel (a)] to a displaced fixed point [panel (b)] evinces the appearance of a stationary secondary modulation of the Faraday state. 
Further increasing $\alpha$ gives rise to a closed invariant curve [panel (c)], signaling
the onset of oscillatory secondary dynamics associated with quasi-periodic evolution, and eventually to a scattered distribution of
points [panel (d)], indicative of chaotic dynamics. 
Other system parameters correspond to the ones of Fig.~\ref{fig:alpha_regimes}.}
\label{fig:poincare_gpe}
\end{figure*}

To capture the underlying nonlinear mode coupling, we construct a nine-mode Galerkin approximation by expanding the condensate wave function as 
\begin{equation}
\psi(x,t)=\sum_m c_m(t)e^{ik_mx},
\qquad k_m=n_mq,
\end{equation}
where $c_m(t)$ denotes the complex amplitude of the momentum mode characterized by wave-number $k_m$. 
Substituting this expansion into the GPE [Eq.~(\ref{eq:GPE})] and projecting onto the Fourier basis functions $e^{ik_mx}$ yields the following coupled equations for the mode amplitudes $c_m(t)$ 
\begin{align}
i\dot c_m={}&(1-i\gamma)(k_m^2-1)c_m \notag\\
&+\left[(1-i\gamma)+2\alpha\cos(2\omega_Dt)\right]
\mathcal{N}_m,
\label{eq:galerkinModel}
\end{align}
where 
$\mathcal{N}_m= \sum_{n_r+n_s-n_p=n_m}c_p^*c_rc_s$ describes the nonlinear coupling between the modes subject to momentum conservation. 
Specifically, we consider the nine momentum components
\begin{equation}
\mathcal{S}=
\{0,\pm q,\pm k_F,\pm(k_F+q),\pm(k_F-q)\}.
\label{eq:nine_modes}
\end{equation}
The zero momentum condensate component and the primary Faraday modes ($\{0,\pm k_F\}$) constitute the dominant Fourier contributions to the Faraday state, while the remaining six modes describe its long-wavelength modulation. 
For $L=32\lambda_F$, we have $k_F=32q$, yielding the mode indices $n_m\in\{0,\pm 1,\pm 31,\pm 32,\pm 33\}$.
These weakly populated lower sidebands are kept in our reduced model since they belong to the Bloch sectors associated with the leading secondary instability and provide additional scattering channels between the more strongly populated modes. 
The nonlinear interaction term $\mathcal{N}_m$ describes scattering processes among the primary Faraday modes, the long-wavelength excitations, and the neighboring sidebands. 
Representative momentum conserving processes include, for instance, $(k_F,0) \leftrightarrow(k_F-q,q)$, 
$(k_F,q) \leftrightarrow (k_F+q,0)$, and $(k_F,k_F) \leftrightarrow (k_F+q,k_F-q)$. 
They provide possible channels for population redistribution between the primary Faraday modes and the excitations underlying their long-wavelength modulation. 


A direct comparison between the stroboscopic evolution of the mode populations at $\alpha=0.11$ within the GPE [Figs.~\ref{fig:9modeAlpha0.11}(a)] and the nine-mode model [Figs.~\ref{fig:9modeAlpha0.11}(b)], unveils that the reduced model captures the recurrent behavior of $\rho_q$ and $\rho_{k_F\pm q}$ and the out-of-phase oscillations of $\rho_{k_F}$.  
It also reproduces the pronounced population asymmetry between the upper and lower sidebands, with
$\rho_{k_F+q}$ being larger than $\rho_{k_F-q}$.  
This response demonstrates that nonlinear interactions among the nine selected modes are sufficient to sustain the oscillatory long-wavelength modulation of the Faraday state. 
However, quantitative differences occur in the oscillation periods and relative mode populations, which are attributed to the absence of additional scattering channels e.g., captured by higher harmonics and other low-momentum excitations. 
Of course, at stronger driving amplitudes we expect that the gradual population of higher-lying momentum  modes may further limit the accuracy of this reduced description. 
Hence, the nine-mode model captures the essential nonlinear dynamics without quantitatively reproducing
the full condensate evolution. 
As a next step, we proceed by analyzing the bifurcations characterizing the formation and evolution of the secondary state. 

\section{Bifurcations and nonlinear evolution of the secondary state}
\label{sec:nonlinear_regime}

To understand how the stationary instability identified in Sec.~\ref{sec:bloch_floquet} gives rise to oscillatory secondary modulations at stronger driving, we examine the bifurcations of the nonlinear Faraday state for increasing interaction modulation amplitude $\alpha$. 
We monitor the population of the leading long-wavelength mode, $\rho_q(t)=\abs{\tilde{\psi}_q(t)}^2$, and the evolution of the associated momentum sidebands. 
Note that for each $\alpha$, the condensate wave function is sampled stroboscopically at intervals
of $T_F$ after the initial transient.

Figure~\ref{fig:alpha_regimes}(a) depicts the maximum and minimum stroboscopic values of $\rho_q$ with respect to $\alpha$. Three distinct dynamical regimes can be discerned. 
Within region (I), referring to the unmodulated Faraday state, the long-wavelength mode population is suppressed.   
At $\alpha_{C2} \approx 0.10675$, a finite population develops continuously, with coinciding maximum and
minimum branches [region (II)], indicating the emergence of a stationary long-wavelength modulation. 
This threshold agrees closely with the Bloch-Floquet prediction of Sec.~\ref{sec:bloch_floquet}, $\alpha_{C2} \approx 0.1066$, with the small discrepancy likely originating from the slow growth of the unstable mode near onset.
Beyond $\alpha_{C3} \approx 0.10875$, the two branches separate [region (III)], signaling the destabilization
of the stationary secondary state toward oscillatory, in practice quasi-periodic dynamics. 
Their increasing separation reflects the growing amplitude of the population oscillations.

The corresponding bifurcation diagram obtained from the nine-mode model [Fig.~\ref{fig:alpha_regimes}(b)] reproduces all three dynamical regimes, with critical amplitudes $\alpha_{C2} \approx 0.10565$ and $\alpha_{C3} \approx 0.10895$. 
We remark that the individual thresholds differ by at most $1\%$ from the ones obtained from the full GPE and the reduced model overestimates the width of the stationary modulation regime by approximately $65\%$.  
Nevertheless, the qualitative agreement between the two bifurcation diagrams demonstrates that nonlinear interactions among the nine selected momentum modes are sufficient to support both stationary and oscillatory secondary states.

\begin{figure}[!htp]
\centering
\includegraphics[width=1\columnwidth]{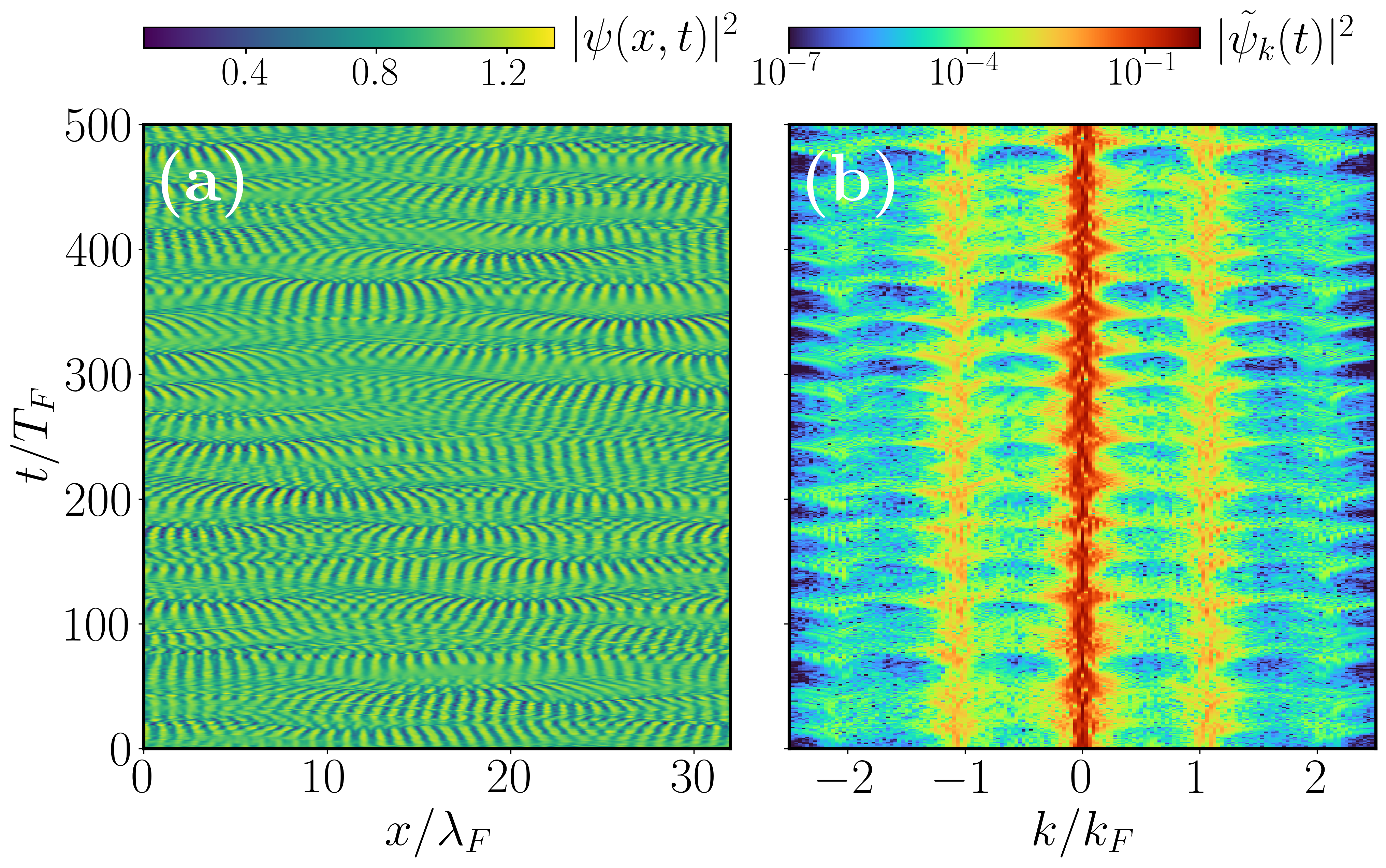}
\caption{(a) Density $\abs{\psi(x,t)}^2$ and (b) momentum distribution $\abs{\tilde{\psi}_k(t)}^2$ (displayed on a logarithmic scale) evolution of the periodically driven condensate at a large modulation amplitude $\alpha=0.2>\alpha_{C3}$, corresponding to Fig.~\ref{fig:poincare_gpe}(d). 
The appearance of spatiotemporal undulations building atop the Faraday density pattern [panel (a)] accompanied by spectral broadening [panel (b)] around the Faraday harmonics and the low-momentum sector suggest the emergence of chaotic behavior. 
The remaining system parameters are the same with the ones of Fig.~\ref{fig:poincare_gpe}.} 
\label{fig:alpha0.2}
\end{figure}

These transitions can be further characterized by the stroboscopic Poincar\'e sections illustrated in Fig.~\ref{fig:poincare_gpe}. 
The trajectories are represented in the complex plane $(\mathrm{Re}\,\hat{\psi}_{k_F+q}, \mathrm{Im}\,\hat{\psi}_{k_F+q})$, where the upper sideband amplitude is expressed relative to the phase of the zero-momentum condensate component as $\hat{\psi}_{k_F+q}(t)= \tilde{\psi}_{k_F+q}(t) \tilde{\psi}_0^*(t)/\abs{\tilde{\psi}_0(t)}$. 
This representation eliminates the global condensate phase evolution while preserving the relative phase
between the two momentum components. 

At $\alpha=0.1050$ [Fig.~\ref{fig:poincare_gpe}(a)], the stroboscopic trajectory reduces to a fixed point at the origin,
reflecting the absence of the upper sideband. 
Turning to $\alpha=0.1075$ [Fig.~\ref{fig:poincare_gpe}(b)], we observe that the fixed point is displaced from the origin, indicating that the sideband acquires a finite amplitude and a well-defined relative phase. 
The condensate thus develops an additional spatial scale, namely $\lambda_q=2\pi/q$, while retaining the temporal periodicity of the underlying Faraday state. 
Interestingly, at $\alpha=0.1100$ [Fig.~\ref{fig:poincare_gpe}(c)], the fixed point is replaced by a closed curve, consistent with a Neimark-Sacker bifurcation~\cite{kuznetsov2008neimark}, the discrete-time counterpart of a Hopf bifurcation~\cite{kuznetsov1998elements}. 
The resulting oscillations introduce an additional characteristic frequency, $\omega_{\mathrm{sec}}=2\pi/T_{\mathrm{sec}}$, while manifesting in momentum space through the recurrent redistribution of population between the primary Faraday modes and the secondary excitations discussed in Sec.~\ref{sec:mode_dynamics}.  
The condensate dynamics is therefore characterized by two distinct spatial scales, i.e. $\lambda_F$ and $\lambda_q$, and two characteristic temporal scales, namely $T_F$ and $T_{\mathrm{sec}}$,
showcasing its quasi-periodicity.
Notably, the trajectory approaches the origin during each secondary cycle, indicating a recurrent suppression of the upper sideband and suggesting a transient weakening of the long-wavelength modulation. 

For even larger modulation amplitudes $\alpha$, the regular oscillatory dynamics gives its place to irregular condensate configurations. 
For instance, around $\alpha=0.200$ [Fig.~\ref{fig:poincare_gpe}(d)], the stroboscopic points occupy an extended region of the complex plane rather than being confined to a closed curve. 
The corresponding condensate density [Fig.~\ref{fig:alpha0.2}(a)] exhibits irregular spatiotemporal variations,
accompanied by a substantial broadening of the momentum distribution around the Faraday harmonics
and within the low-momentum sector [Fig.~\ref{fig:alpha0.2}(b)]. 
Unlike the regular oscillatory regime, this dynamics involves nonlinear interactions among various modes, whose populations fluctuate irregularly in time. 
The complex dynamics of the coupled momentum modes is indicative of spatiotemporal chaos, with the primary Faraday wavelength remaining the dominant spatial scale despite the irregular modulation of the underlying density wave.


\section{Two-dimensional stripe instability}
\label{sec:SI_2D}

\begin{figure*}[!htp]
\centering
\includegraphics[width=\textwidth]{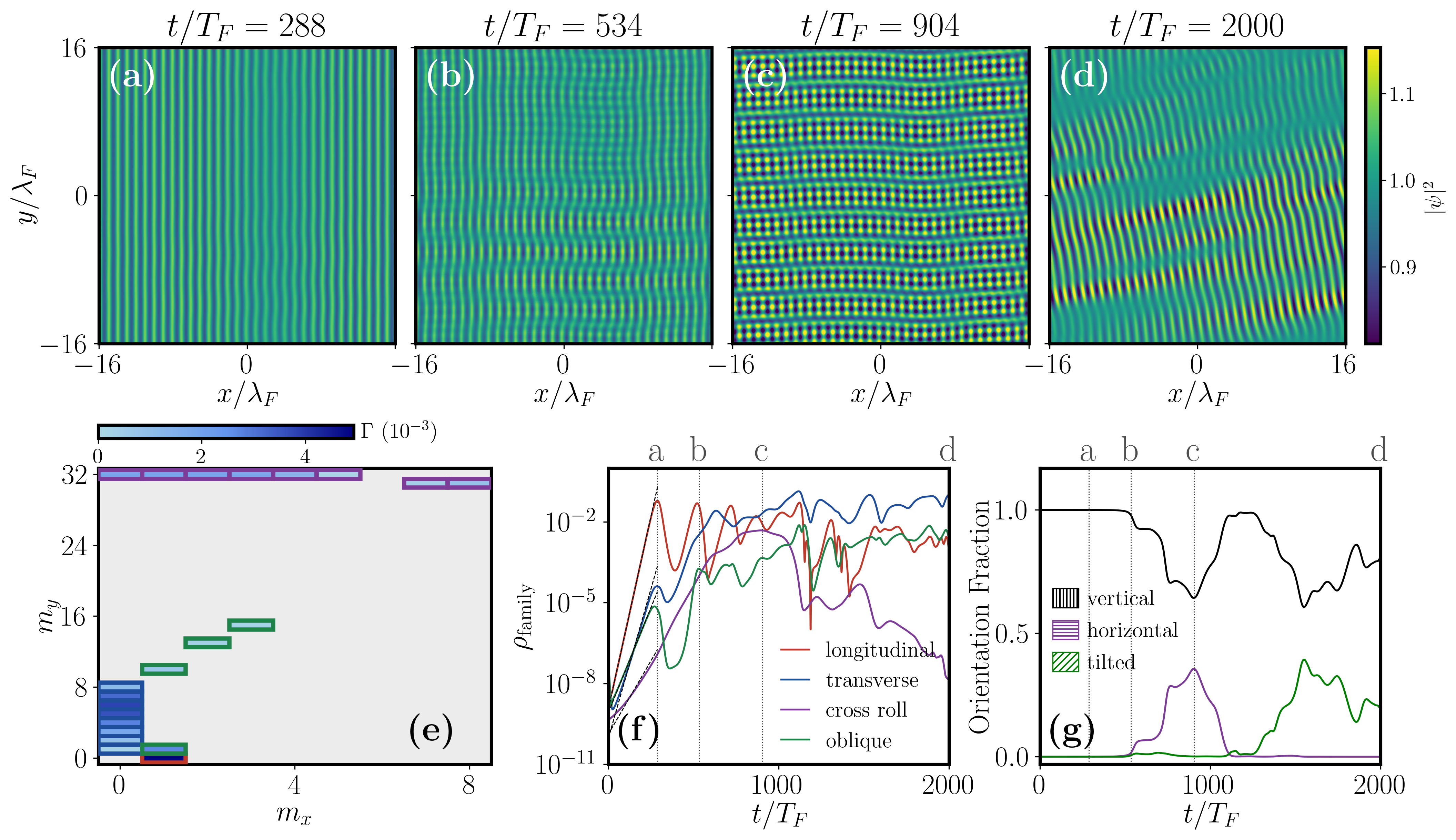}
\caption{(a)-(d) Density snapshots $\abs{\psi(x,y,t)}^2$ (see legends), visualizing 2D secondary instabilities of the Faraday stripe manifested by (a) longitudinal modulation, (b) stripe bending, (c) a transient square-lattice configuration, and (d) tilted stripes separated by domain walls.  
(e) Leading Floquet growth rate, $\Gamma_{\max}$, for the Bloch sectors $\mathbf{q}=(m_x,m_y)k_F/32$.
Unstable sectors are classified as longitudinal (red), transverse (blue), cross-roll (purple), and oblique
(green), while stable sectors are gray shaded. 
(f) Populations of the instability families obtained from the GPE dynamics (solid curves) and their
predicted exponential growth $e^{2\Gamma_{\max}t}$ (dashed curves).  
(g) Fractions of spectral weight associated with vertical, horizontal, and tilted stripes.
Vertical dashed lines in panels (f), (g) mark the time-instants depicted in panels (a)-(d).  
The 2D system experiences periodic boundary conditions in a domain of length $L_x=L_y=32\lambda_F$, while $\alpha=0.11$, $\gamma=0.03$, and $\omega_D=0.3\pi$.}
\label{fig:2dcombined}
\end{figure*}

The involvement of transverse degrees-of-freedom naturally gives access to additional instability channels that may significantly alter the nonlinear dynamics of Faraday patterns~\cite{ZhangPRL1995,kudrolli1996patterns} when compared to their 1D counterparts. 
To explore their importance, we next perform time-dependent simulations of the respective 2D dissipative GPE with modulation amplitude $\alpha=0.11$ in a  square domain of length $L_x=L_y=32\lambda_F$ using periodic boundary conditions.  
As an initial configuration, we employ the saturated Faraday state characterized by wave-vector $\mathbf{k}_F=(k_F,0)$ and imprint weak  Gaussian white noise in both spatial directions 
\footnote{We add weak complex Gaussian white noise of amplitude
$2\times10^{-4}$ to the initial state.}, hence avoiding preferential seeding of  any secondary excitation.  
As such, the initial density structure is periodic along $x$ and uniform along $y$ featuring stripe patterns 
parallel to the $y$-direction.  
As can be readily seen in Figs.~\ref{fig:2dcombined}(a)-(d), there are prominent modifications in both the density patterns and the local orientation of the Faraday stripes. 
Indeed, the originally straight Faraday stripes develop a longitudinal modulation [Fig.~\ref{fig:2dcombined}(a)], subsequently undergo bending [Fig.~\ref{fig:2dcombined}(b)], and assemble in a transient square-lattice configuration [Fig.~\ref{fig:2dcombined}(c)] before reorganizing into tilted stripes separated by low-contrast domain walls [Fig.~\ref{fig:2dcombined}(d)].

To identify the instability channels responsible for this evolution,
we extend the Bloch-Floquet stability analysis of the saturated 1D stripe discussed in Sec.~\ref{sec:bloch_floquet} to include perturbations with a
finite transverse wave-number. 
In particular, exploiting the spatial periodicity of the initial Faraday state 
across $x$ and its translational invariance along the $y$-direction, we express
the perturbation as 
\begin{equation}
\delta\psi=
e^{i(q_xx+q_yy)}U(x,t)
+
e^{-i(q_xx+q_yy)}V^*(x,t),
\end{equation}
where $U(x,t)$ and $V(x,t)$ are periodic along the $x$-direction with period $\lambda_F$. 
Also, for the finite square domain considered herein, the accessible perturbation 
wave-vectors read 
\begin{equation}
\mathbf{q}=(m_x,m_y)\frac{k_F}{32},
\end{equation}
with integer $m_x$ and $m_y$. 
Each pair $(m_x,m_y)$ defines a distinct Bloch sector, with $q_x\in[-k_F/2,k_F/2)$ restricted to
the first Brillouin zone, while $q_y$ is an ordinary transverse wave-number (i.e. it does not satisfy the previous restriction). 
Following the procedure outlined in Sec.~\ref{sec:bloch_floquet}, the leading Floquet growth rate 
within each sector is obtained from the eigenvalues $\sigma_j$ of the underlying monodromy matrix 
as
\begin{equation}
\Gamma_{\mathrm{max}}(q_x,q_y)
=
\max_j\frac{1}{T_F}\ln|\sigma_j|,
\end{equation}
where $T_F$ is the Faraday period.

The resulting Floquet growth-rate spectrum, illustrated in Fig.~\ref{fig:2dcombined}(e), reveals four distinct families of unstable excitations dubbed as longitudinal, transverse, cross-roll, and oblique which are analyzed below.  
These are classified according to the orientation and magnitude of their Bloch wave-vectors and their effects on the underlying Faraday stripe~\cite{ZhangPRL1995,staliunas2003transverse,DaudetEL1995}. 
Their manifestation can be inferred from the density distributions identified in the GPE evolution [Figs.~\ref{fig:2dcombined}(a)-(d)]. 
More concretely, we observe: 
(i) \emph{Longitudinal instabilities} ($q_y=0$), where only the sector $(1,0)$ is unstable for the used system size. 
This sector exhibits the largest growth rate among all unstable ones and corresponds to the secondary instability identified in the 1D setting. 
Its development leads to long-wavelength modulations of the condensate density and variations in the local wavelength, while preserving the orientation of the Faraday stripes.
(ii) \emph{Transverse instabilities} ($q_x=0$), which extend over the sectors $(0,1)$-$(0,8)$, with the fastest growth occurring at $(0,6)$. 
These excitations induce spatial phase modulations of the Faraday density wave along the transverse direction, resulting in spatially dependent displacements of the stripes along the $x$-direction and, consequently, their bending. 
(iii) \emph{Cross-roll instabilities} ($q_y\simeq k_F$), with the fastest growing sector being $(2,32)$. 
These instabilities are associated with the primary parametric resonance discussed in Sec.~\ref{sec:primary_instability}, but now acting predominantly along the transverse direction.  
The presence of the initial Faraday stripe reduces the growth rate of these excitations but does not prevent the formation of Faraday density waves along the transverse direction. 
Accordingly, the coexistence of two approximately perpendicular density waves favors the formation of a 
square-lattice pattern.  
(iv) \emph{Oblique instabilities} ($q_x,q_y\neq0$), with the largest growth rate occurring in the sector $(1,1)$. Similarly to the longitudinal instability, these excitations induce spatial modulations of the density along directions inclined with respect to the primary Faraday wave-vector.

To quantify the relative strength of these instability channels, we summarize in Table~\ref{tab:2d} the fastest growing Bloch sector and its associated Floquet growth rate for each family. 
It becomes apparent that the longitudinal instability dominates the linear growth stage, while the consequent spatial organization of the condensate depends on the nonlinear competition among the unstable excitations. 
To further elaborate on this competition, we next examine the temporal evolution of the mode populations associated with each instability family and the accompanying changes in stripe orientation.

\begin{table}
\centering
\setlength{\tabcolsep}{11pt}
\begin{tabular}{|l|c|c|}
\hline 
\textbf{Instability family} & $\boldsymbol{(m_x,m_y)}$ & $\boldsymbol{\Gamma_{{\rm max}} (10^{-3})}$\\
\hline 
Longitudinal & $(1,0)$ & 4.93\\ \hline 
Transverse   & $(0,6)$ & 3.83\\ \hline 
Oblique      & $(1,1)$ & 2.70\\ \hline 
Cross-roll   & $(2,32)$ & 1.88\\
\hline 
\end{tabular}
\caption{Fastest growing unstable Bloch sectors (second column) and associated Floquet growth rates $\Gamma_{\max}$ (third column) for each instability family (first column)
of the 2D Faraday stripe at $\alpha=0.11$. 
The parametrization of the Bloch wave-vector follows 
$\mathbf{q}=(m_x,m_y)k_F/32$.}
\label{tab:2d}
\end{table}

To monitor the nonlinear development of the individual instability families, we sample the condensate wave
function ($\psi(x,y,t)$) stroboscopically at intervals of $T_F$ and calculate its Fourier components
$\tilde{\psi}_{\mathbf{k}}(t)$.
The momentum components associated with a Bloch sector $(m_x,m_y)$ and its symmetry related sectors
have wave-vectors of the form 
\begin{equation}
\mathbf{k}=
(32j\pm m_x,\,\pm m_y)\frac{k_F}{32},
\end{equation}
with $j$ being an integer.  
The population associated with each instability family is obtained by summing $\abs{\tilde{\psi}_{\mathbf{k}}(t)}^2$
over the Fourier components belonging to its unstable Bloch sectors, see Fig.~\ref{fig:2dcombined}(f). 
Note that in order to characterize the accompanying changes in stripe orientation [Fig.~\ref{fig:2dcombined}(g)], we analyze the angular distribution of the spectral weight near $\abs{\mathbf{k}} \approx k_F$. 
The spectral weight within $15^\circ$ of the $k_x$ and $k_y$ axes is associated with vertical and
horizontal stripes, respectively, while the remaining weight corresponds to tilted stripes. 

During the initial stage, where the evolution follows the  predictions of linear
stability analysis, the population of each instability family grows approximately as $e^{2\Gamma_{{\rm max}} t}$, where $\Gamma_{{\rm max}}$ is the Floquet growth rate of its fastest growing Floquet sector, as shown by the dashed lines in Fig.~\ref{fig:2dcombined}(f). 
The longitudinal family exhibits the most rapid growth and saturates first. 
At this stage, the condensate retains its initial stripe orientation, while developing long-wavelength
density modulations along $x$ [Fig.~\ref{fig:2dcombined}(a)], a behavior that is consistent with the
secondary dynamics identified in 1D. 
Following saturation, the longitudinal mode population undergoes
recurrent oscillations, 
reminiscent of the oscillatory regime discussed in Sec.~\ref{sec:nonlinear_regime}, while the genuinely 2D instability families continue to grow.

Afterwards, the transverse excitations become prominent, leading to the bending of the Faraday stripes [Fig.~\ref{fig:2dcombined}(b)]. 
This instability family eventually acquires the largest population compared to the other 2D ones.
In contrast, the cross-roll excitations grow slower but their eventual saturation introduces a pronounced perpendicular component
into the Faraday pattern. 
The coexistence of the two stripe orientations results in the transient square-lattice configurations arranged
in bands along $y$ [Fig.~\ref{fig:2dcombined}(c)]. 
This spatial reorganization is also reflected in the pronounced increase of the spectral weight associated with horizontal stripes in Fig.~\ref{fig:2dcombined}(g).
Interestingly, square-lattice patterns have also been 
experimentally observed in parametrically driven 2D 
BECs~\cite{liebster2025observation}, where nonlinear mode coupling 
leads to their stabilization.

The cross-roll population subsequently decreases by several orders of magnitude, accompanied by the disappearance of the
horizontal stripes and a temporary recovery of a pattern dominated by vertical stripes. 
At later times, an increasing fraction of the spectral weight is associated with tilted stripes [Fig.~\ref{fig:2dcombined}(g)]. 
This is in line with the appearance of domains of differently oriented density waves separated by regions of weakened density
modulation [Fig.~\ref{fig:2dcombined}(d)].
The transverse and oblique families remain strongly populated throughout this stage, corroborating their participation in the spatial reorganization of the condensate.  
The pattern continues to evolve and does not reach a stationary configuration at least within the simulated evolution times.
Concluding, the hierarchy of linear growth rates does not uniquely determine the subsequent spatial
organization of the condensate. 
Instead, nonlinear competition among the unstable excitations determines the possible nonequlibrium density configurations. 
This extends the secondary dynamics beyond the long-wavelength modulations encountered in 1D to encompass the re-orientation of parametrically generated density waves.


\section{Conclusions and Future Perspectives}
\label{sec:conlusion}

We have investigated the origin and formation of secondary instabilities in the ensuing nonlinear dynamics of Faraday states in 1D BECs under periodic driving of the interatomic interactions. 
Our approach to characterize the destabilization of the nonlinear Faraday state, is based on the dissipative GPE simulations, incorporating phenomenological damping to account for the coupling to a thermal cloud, combined with Bloch-Floquet stability analysis. 
In contrast to the conventional primary parametric instability, which amplifies excitations within independent Bogoliubov wave-number sectors of a homogeneous condensate, the secondary instability develops on a nonlinear, spatiotemporally periodic background and involves the coupling of perturbations with wave-numbers differing by integer multiples of the primary Faraday wave-number. 
This coupling accounts for the simultaneous emergence of low-momentum excitations and neighboring sidebands of the primary Faraday modes.

The nonlinear saturation of the primary parametric instability gives rise to a subharmonic standing density wave (Faraday state) which is linearly stable within a narrow interval of modulation amplitudes above the primary instability threshold. 
Above this interval, the leading secondary instability gives rise to a state that is stationary in the stroboscopic sense and is connected to the longest modulation wavelength supported by the system, inducing spatial variations of the density contrast and local wavelength. 
Specifically, a larger modulation amplitude destabilizes 
secondary state featuring a transition resembling a Neimark-Sacker bifurcation. 
The latter is associated with a recurrent population redistribution among the coupled participating  momentum modes. 
The underlying non-equilibrium dynamics exhibits a separation of spatial and temporal scales, with the secondary modulation wavelength and oscillation period exceeding those of the primary Faraday wave-number. 
A further increase of the driving amplitude yields spectral broadening and irregular condensate configurations suggesting of spatiotemporal chaos. 
Simultaneously, the primary Faraday wavelength is the dominant spatial scale. 
Overall, the aforementioned behavior characterizing the secondary instability persists for different system sizes and damping strengths as outlined in Appendix~\ref{sec:appendix}. 
In particular, an increasing system size narrows the stability interval of the nonlinear Faraday state, while stronger dissipation shifts the secondary instability threshold to larger modulation amplitudes.

Additionally, we argue that a nine-mode Galerkin reduction incorporating the zero-momentum condensate component, the primary Faraday modes, the long-wavelength excitations, and four associated sidebands qualitatively reproduces the stationary and oscillatory secondary states. 
This pertains to the population asymmetry between the upper and lower sidebands. 
Despite quantitative differences in the oscillation periods and mode populations, this agreement demonstrates that nonlinear interactions among a restricted set of momentum modes are sufficient to describe the qualitative dynamics of the secondary instability. 

Moreover, we extend our analysis to two dimensions revealing the involvement of additional instability channels associated with transverse, oblique, and cross-roll perturbations. 
The initial population growth of the different instability families is in line with the Bloch-Floquet predictions, while the longitudinal instability exhibits the largest growth rate. 
The subsequent nonlinear competition among these channels induces stripe bending, transient square lattice configurations, and tilted stripes separated by low contrast domain walls. 
The resulting pattern selection is therefore governed not solely by the dominant linear instability but also by the nonlinear evolution of competing excitations. 
Secondary instabilities thus govern not only the amplitude and spatial phase of parametrically generated density waves but also their orientational dynamics.

Our results pave the way for engineering pattern formation and associated nonlinear mode coupling in quantum fluids  beyond the conventional primary resonance. 
An important future direction is to investigate the impact of quantum fluctuations, utilizing beyond mean-field approaches~\cite{mistakidis2018correlation,cao2017unified}, on the instability thresholds,  nonlinear saturation, and population transfer between competing momentum modes. 
Another promising avenue is to extend this investigation to multi-component~\cite{KevrekidisFrantzeskakis2016} and spinor condensates~\cite{Spinor_Dan,mistakidis2023few}, where additional collective excitation branches and intercomponent couplings can introduce competing instability channels and qualitatively different mode selection mechanisms. 
Along these lines, dipolar BECs may offer additional intriguing possibilities due to their nonlocal and anisotropic interactions,
as well as due to their roton-like spectral features~\cite{LahayeEtAl2009}. 
The presence of the latter could substantially alter the dynamical stability of Faraday patterns~\cite{chomaz2023dipolar,Sumit_Faraday} 
and facilitate formation of secondary instabilities in quantum fluids.

\acknowledgments
We gratefully acknowledge our Param-Ishan and Param Kamrupa supercomputing facility (IITG), where all numerical simulations were performed. 
P.M. gratefully acknowledges  research fellowship from MoE, India. 
K.S. acknowledges support by the Spanish Ministry of Science, Innovation and Universities (MICINN) under project PID2022-138321NB-C21. 
This material is based upon work supported by, or in part by, the Army Research Laboratory and the Army Research Office under contract/grant number W911NF261A043.
This material is partially based upon work supported by the U.S. National Science Foundation under the award PHY-2408988 (PGK).

\appendix \label{app} 
\counterwithin{figure}{section}

\section{Impact of system size and damping on the secondary instability dynamics}
\label{sec:appendix}

\begin{figure*}
\centering
\includegraphics[width=1\linewidth]{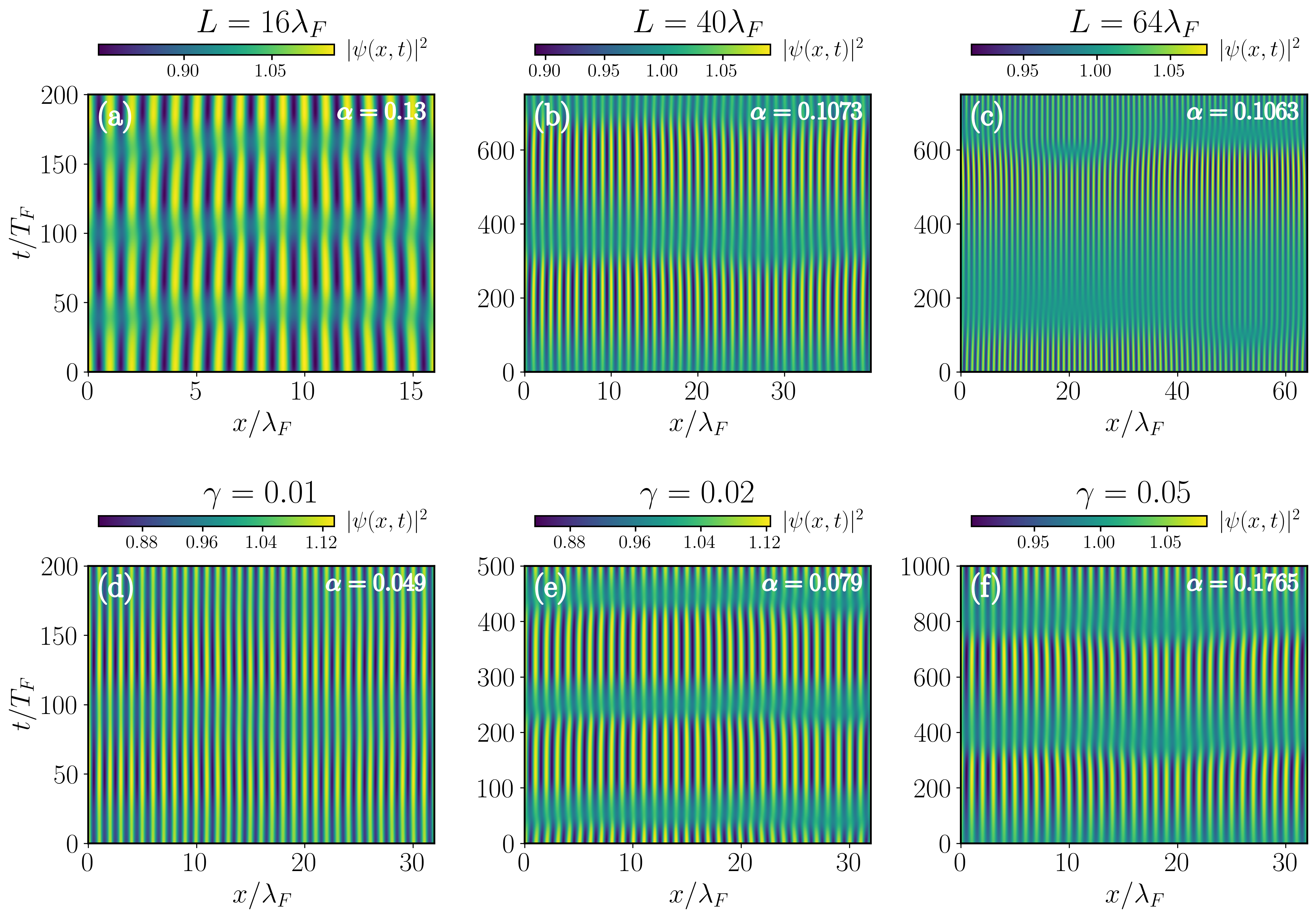}  
\caption{Spatiotemporal evolution of the 1D density $\abs{\psi(x,t)}^2$ for varying (a)-(c) system size $L$ with fixed $\gamma=0.03$ and (d)-(f) damping coefficient $\gamma$ using $L=32\lambda_F$.
The persistence of secondary long-wavelength modulations (i.e. bending and compression of the Faraday stripes) for different system sizes and damping strengths is observed.  
The employed modulation amplitudes $\alpha$ (see legends) are chosen to be larger than the secondary instability threshold $\alpha_{C2}$ such that the latter is well-developed, while $\omega_D=0.3\pi$.}
\label{fig:appendix}
 \end{figure*}

To address the robustness of the secondary instability discussed in the main text, in this Appendix we explore the nonlinear Faraday dynamics for different system sizes $L$ and phenomenological damping coefficients $\gamma$. 
Representative density evolutions for different modulation amplitudes ($\alpha$) above the secondary instability threshold are depicted in Fig.~\ref{fig:appendix}.  
The Bloch-Floquet analysis reveals that, for all parameter combinations investigated herein,  the first unstable perturbation corresponds to the smallest nonzero accessible wave-number, i.e. $q_1=2\pi/L$.

Specifically, the dependence of the secondary dynamics on the system size is illustrated in Figs.~\ref{fig:appendix}(a)-(c) for distinct $L$ and constant damping $\gamma=0.03$. 
Irrespectively of the $L$ value, we observe that the Faraday density wave exhibits spatial and temporal undulations of its density contrast and local wavelength. 
Also, the secondary instability threshold decreases from $\alpha_{C2} \approx 0.1197$ for $L=16\lambda_F$ to $0.1053$ and $0.1043$ for $L=40 \lambda_F$ and $L=64\lambda_F$ (not shown for brevity). 
This trend reflects the long-wavelength nature of the instability. 
Namely, larger systems accommodate perturbations with smaller wave-numbers that become
unstable at weaker driving amplitudes. 
As such, the interval of modulation amplitudes separating the primary and secondary instability thresholds gradually narrows for larger system sizes.

On the other hand, the effect of dissipation for various $\gamma$ values is shown in Figs.~\ref{fig:appendix}(d)-(f) when $L=32\lambda_F$ is kept fixed.  
Particularly, it turns out that an increasing damping coefficient shifts the secondary instability threshold from $\alpha_{C2} \approx 0.0453$ for $\gamma=0.01$ to $0.1746$ for $\gamma=0.05$, in a similar fashion to the behavior of  the primary instability threshold. 
This behavior reflects the competition between parametric driving and dissipation, meaning that stronger damping requires larger modulation amplitudes for the collective excitations to acquire positive Floquet growth rates. 
However, recurrent long-wavelength density modulations persist for the damping strengths studied herein, which is another manifestation of the robustness of the secondary dynamics further facilitating its experimental observation in suitable ultracold atom experiments.

\bibliography{ref.bib} 
\end{document}